\documentclass[conference,compsoc]{IEEEtran}
\IEEEoverridecommandlockouts
\usepackage{booktabs}
\usepackage[T1]{fontenc}
\usepackage[utf8]{inputenc}
\usepackage{graphicx}
\usepackage{xcolor}
\usepackage{amsmath,amssymb}
\usepackage{url}
\usepackage{balance}
\usepackage[hidelinks]{hyperref}
\usepackage{array}
\usepackage{fontawesome5}
\usepackage{listings}
\usepackage{tikz}
\usetikzlibrary{positioning, arrows.meta, calc, fit}
\usepackage{enumitem}
\lstdefinestyle{code}{
  basicstyle=\ttfamily\footnotesize, breaklines=true, frame=single,
  columns=fullflexible, keepspaces=true, showstringspaces=false,
  xleftmargin=2pt, framexleftmargin=2pt,
}
\newcommand{\attack}{ATT\&CK}

\title{Introducing SHARP: Autonomous, Host-Agnostic Behavioural Detection from Raw Endpoint Telemetry
}

\author{\IEEEauthorblockN{Even Eilertsen}
\IEEEauthorblockA{\textit{University of Oslo} \\
Oslo, Norway \\
\texttt{eveneil@ifi.uio.no}}
\and
\IEEEauthorblockN{Vasileios Mavroeidis}
\IEEEauthorblockA{\textit{University of Oslo} \\
Oslo, Norway \\
\texttt{vasileim@ifi.uio.no}}
\and
\IEEEauthorblockN{Gudmund Grov}
\IEEEauthorblockA{\textit{Norwegian Defence Research Establishment (FFI)} \\ \& \textit{University of Oslo} \\
Kjeller, Norway \\
\texttt{Gudmund.Grov@ffi.no}%
\thanks{This research was funded by the European Union as part of the Horizon Europe project SYNAPSE (GA No. 101120853). Views and opinions expressed are, however, those of the author(s) only and do not necessarily reflect those of the European Union. Neither the European Union nor the granting authority can be held responsible for them.}\\}
}

\begin{document}
\maketitle

\begin{abstract}
Cyber threat intelligence is shared at different levels of abstraction and detail, ranging from high-level adversary trends and techniques to specific indicators of compromise, such as file names, hashes, and IP addresses. Operational detection mechanisms frequently rely on such indicators, which occupy the lower levels of the Pyramid of Pain \cite{bianco2013pyramid} and are susceptible to evasion through relatively simple changes to adversary-controlled artefacts and infrastructure. This paper presents SHARP, an autonomous system that produces intelligence at a higher level of the pyramid in the form of behavioural detection rules that remain effective despite such changes. The system operates in two stages. In the first stage, a multi-agent system investigates a compromised host using raw telemetry comprising millions of events that exceed current model context windows. Without prior knowledge of the attack, the system records each finding as a behaviour, together with its inferred intent and corresponding MITRE \attack{} technique. In the second stage, a language-model component transforms each finding into a detection rule that is less dependent on specific attributes, such as exact host or file names and addresses. A deterministic validation step retains only rules that discover the attack and discards those that match activity on a set of benign hosts. We evaluate the system using two datasets. ProvSec \cite{shrestha2023provsec}, a Linux exploit dataset, and DARPA OpTC \cite{anjum2021optc}, a red-team attack campaign on a Windows network. Using five different language models, we generate rules from a single compromised host and evaluate each rule on that host and several host variants with modified parameters to see how the rule behaves. The results demonstrate that rules relying on exact indicators become less effective when files are renamed, whereas the generated behavioural rules remain effective across a wider range of parameter changes, with most also identifying other victims of the same campaign. This preliminary work investigates an approach to generating shareable cyber threat intelligence, with the resulting detection rules intended to support threat hunting activities while requiring further validation before fully automated deployment.
\end{abstract}

\begin{IEEEkeywords}
cyber threat intelligence, behavioural detection, MITRE \attack{}, LLM agents, Sigma, detection engineering
\end{IEEEkeywords}

\section{Introduction}
\label{sec:intro}
Cyber threat intelligence spans different levels of abstraction and granularity, from adversary tactics, techniques, and procedures (TTPs) to specific technical indicators such as file hashes, file names, and IP addresses. Much of the detection content in a security operations centre still relies on these discrete technical indicators. However, such indicators are often inexpensive for adversaries to modify and may be specific to particular environments. Consequently, shared indicators of compromise (IoCs) may become obsolete before deployment and inert on a host that has not seen that exact artefact. The Pyramid of Pain~\cite{bianco2013pyramid} categorises indicators according to the effort required by adversaries to circumvent their detection value. Atomic artefacts at the lower levels can typically be modified at little operational cost, whereas changes to tools, techniques, and procedures at higher levels require more substantial modifications to adversary behaviour and capabilities.

A more durable detection signal describes the attacker's actions. Indicators of Behaviour, developed as a community effort under the Open Cybersecurity Alliance \cite{oca2023iob}, and attack-pattern extraction such as LADDER \cite{alam2023ladder}, capture sequences of actions that carry a higher cost to change. Above behaviour sits intent, the goal the attacker is pursuing. MITRE \attack{} names fourteen such goals, the tactics, from Discovery to Exfiltration. In this paper, a finding's intent is an inferred short sentence in plain words, and its tactic is the \attack{} category it is associated with. A detection written at the behaviour level, such as ``\emph{a program running from a temporary directory opens a connection to an external address}'', should survive a campaign in which addresses and filenames change or diversify. Deriving such behavioural findings and their underlying intent from raw telemetry requires substantial contextual interpretation and analyst effort. This challenge motivates our investigation into whether autonomous language-model agents can perform this analysis and transform the resulting findings into detection rules that remain effective as attack parameters change.

Our work builds on two adjacent lines of research. The first reconstructs attacks from \emph{provenance}, using the causal relationships among system events to establish which processes were executed and which files and network addresses they interacted with \cite{cheng2024kairos,inam2023sok}. The second uses language-model agents to investigate host activity and derive findings such as attack verdicts or attack graphs \cite{mukherjee2025provseek,freitas2026dtda}. Both provide paradigms for establishing what occurred on an investigated host. Our work draws on these paradigms and extends the analysis towards generating portable behavioural detections. We investigate this transition by deriving detection rules from host-level findings and evaluating whether they remain effective as attack parameters change and when applied to other victims of the same campaign. 

In this context, we propose SHARP (Shareable Host-agnostic ATT\&CK-tagged Rules from Provenance), a two-stage framework that connects host-level investigation with the generation and validation of portable behavioural detection rules. In the first stage, a multi-agent system reads a host's raw telemetry without prior knowledge of the attack, autonomously decides what to investigate, executes corresponding queries, and consolidates the results into validated findings, each represented as a behaviour with its inferred intent and associated \attack{} tactic and technique. In the second stage, a language-model component rewrites each finding as a host-agnostic detection rule, while a deterministic validation gate retains only the rules that are precise enough to publish and returns the remaining rules for revision.
The work examines the following three research questions:
\begin{enumerate}[nosep, leftmargin=3.4em, label=\textbf{RQ\arabic*}]
\item Can a system of language-model agents, given the raw telemetry of a single host and no prior knowledge of the attack, produce shareable, host-agnostic behavioural detection rules?
\item To what extent do those rules withstand low-cost changes at the base of the Pyramid of Pain, such as renamed files and moved servers, and transfer to another victim of the same campaign?
\item To what extent do the resulting outcomes vary across language models, from large cloud-based models offered by major providers to open-weight models running on a single local GPU?
\end{enumerate}

We evaluate SHARP as a proof of concept using two datasets consisting of a red-team campaign and three single-exploit scenarios. The resulting evaluation is intended to demonstrate feasibility and should not be interpreted as a benchmark. Our contributions are as follows.

\begin{enumerate}[nosep] 
\item \textbf{SHARP}: an end-to-end pipeline from raw telemetry to validated, \attack{}-tagged behavioural detection rules, produced autonomously and without access to ground truth. Prior language-model work maps \attack{} techniques from written incident reports \cite{alam2023ladder}. SHARP instead starts from millions of raw events and derives the underlying behaviour directly from telemetry. 
\item \textbf{The gate}: a deterministic, model-free check that admits a rule only if it detects the attack and produces no matches on benign hosts. In our experiments, our gate rejected about two-thirds of the proposed rules. 
\item \textbf{An evaluation} of shareability, which measures what a detection matches on a mutated copy of the source host, another victim of the same campaign, and benign hosts. 
\item \textbf{An empirical comparison}, on the red-team campaign, between exact indicators at the base of the Pyramid of Pain and behavioural rules higher in the pyramid, derived from the same investigations and evaluated using the same four-column test (Section~\ref{sec:optc}). 
\end{enumerate} 

The rest of the paper is organised in the following way. Section~\ref{sec:related} covers background theory and related work. Section~\ref{sec:threat} sets out the threat model and scope, and Section~\ref{sec:system} presents our approach. Section~\ref{sec:method} focuses on our evaluation methodology, and Section~\ref{sec:results} reports the results. Section~\ref{sec:limitations} discusses current limitations and possible ways to address them, and Section~\ref{sec:conclusion} concludes the paper.

\section{Background and related work}
\label{sec:related}

\textbf{Provenance-based intrusion detection.} A large body of work reconstructs attacks from system-event provenance and emits an anomaly score, a
verdict, or a reduced graph. Learning-based detectors such as KAIROS \cite{cheng2024kairos} and FLASH \cite{rehman2024flash} score events or nodes, while rule-based systems such as HOLMES \cite{milajerdi2019holmes} and RapSheet \cite{hassan2020rapsheet} match information flows to expert-authored \attack{} rules and produce a tactic-annotated graph. 
Recent studies \cite{zipperle2022provenance,inam2023sok} frame the design space and note that published approaches rarely measure cross-host or cross-dataset generalisation.

\textbf{LLM agents over provenance.} ProvSEEK \cite{mukherjee2025provseek} orchestrates bounded SQL queries with retrieval over cyber threat intelligence (CTI) to produce ground-truth-verifiable forensic summaries. The Dynamic Threat Detection Agent \cite{freitas2026dtda} is a planner-executor over enterprise telemetry that emits explainable alerts under prompt-contract guardrails. Both report investigation quality and precision, and both are close methodological predecessors to this paper's investigation stage, which follows a task-decomposed agentic design for security operations \cite{eilertsen2025agentic}.

\textbf{Mapping to \attack{} and detection-as-code.} Technique extraction from text and behaviour is studied by TRAM-style classifiers and recent LLM methods \cite{you2024twostage,alam2023ladder}, which find explicit textual mentions easier to map than inferred behaviour, and intent has likewise been inferred from email text for phishing \cite{eilertsen2025phishing}. LLMCloudHunter \cite{schwartz2025llmcloudhunter} generates Sigma rules from cloud CTI with syntactic validation.

\textbf{Indicator durability and evaluation.} Durability is modelled by the Pyramid of Pain \cite{bianco2013pyramid}, carried forward by Indicators of Behaviour \cite{oca2023iob} and attack-pattern extraction \cite{alam2023ladder}. The finding that the most transferable behaviours also trigger on benign traffic is an instance of the base-rate fallacy \cite{axelsson2000baserate}. 

\textbf{Position of this work.} The works above focus on detecting or describing an attack on the host where it occurred, while prior rule-generation work starts from written reports or external CTI. SHARP connects these directions by turning findings from host telemetry into executable, host-agnostic detections and evaluating their robustness on modified hosts, held-out benign hosts, and another victim of the same campaign.

\subsection{Datasets}
\label{sec:datasets}

We use two datasets with complementary properties. ProvSec \cite{shrestha2023provsec} is a Linux dataset of host provenance telemetry (process, file, and network events) comprising eleven scenarios in which each scenario is a single CVE exploited on an otherwise clean host, paired with a matched benign recording. This study uses the following three: scenario 02 (an Apache path traversal, CVE-2021-41773), scenario 03 (a Ghostscript remote-code-execution, CVE-2018-16509), and scenario 07 (a Redis
remote-code-execution, CVE-2022-0543). The benign recordings of all eleven scenarios are among the benign hosts the gate compares against. In scenario 02, the attacker uses a path-traversal flaw in the Apache web server to read files outside the web root and run commands through it. In scenario 03, a crafted document makes Ghostscript run commands. In scenario 07, a flaw in Redis's Lua scripting lets a client run commands on the server. ProvSec provides a controlled setting with a clean attack-to-benign contrast per scenario, although each scenario is limited to a single exploit.

DARPA OpTC \cite{anjum2021optc, darpa2020optcdata} is a Windows enterprise dataset from a red-team exercise on a network of instrumented hosts, recording process, file, network, registry, and thread events. This study uses its Day 3 ``malicious upgrade'' campaign, in which the red team compromises one host and moves to a second. A single host contains approximately 1.2 million events. Three hosts are central to our experiments. Host 0051 is the source host and first victim, from which the rules are generated. Host 0351 is a second victim in the same campaign, and Host 0052 is the matched benign host used by the gate, together with 47 other benign hosts recorded in the same two subnets that day. A further 50 benign hosts from two other subnets are held out from the gate and used only for the false-positive evaluation. None appears in the red team's log. Of these 50 hosts, 24 were also recorded one week earlier, and those earlier recordings are the source of the benign baseline used during investigation. Their evaluation traces are therefore unseen by the gate, although these 24 hosts are not entirely unseen by the system. Section~\ref{sec:limitations} discusses the implications of this overlap for the precision results. OpTC provides the multi-host campaign needed to evaluate transfer to a second victim.

\section{Threat model and scope}
\label{sec:threat}

We assume a defender with access to endpoint telemetry for a host of interest, comprising process, file and network events and, on Windows, registry and thread events, together with a benign baseline derived from comparable clean hosts. No prior knowledge of the attack is assumed, and the system receives no attack indicators, host names or techniques. Ground truth is reserved for offline evaluation after the investigation is complete to score the results and is never provided to the system or included in any prompt.

This work focuses on post-compromise investigation of a single host, generating shareable detection content, and evaluating that content for durability and transfer. Real-time detection, multi-host correlation and adversarial manipulation of the language model fall outside the scope of the study. The agents are exposed to attacker-controlled strings, including command lines and file and process names, while the language models may also produce unsupported interpretations or entities during investigation. Two deterministic mechanisms constrain the propagation of such errors. The no-fabrication guard removes referenced entities that do not occur in the host telemetry, while the gate rejects generated rules that fail its attack- and benign-host acceptance criteria. Whether planted text can suppress a finding is not tested. Separately, we assume that an adversary can rename or re-host selected artefacts between victims, reflecting the low cost of changing indicators. The mutation test simulates these changes and evaluates whether the generated behavioural rules remain effective.

\section{SHARP Architecture and Workflow}
\label{sec:system}

\begin{figure}[h]
\centering
\begin{tikzpicture}[
  node distance=4.5mm,
  det/.style={rectangle, rounded corners, draw, fill=gray!10,
              text width=6.6cm, align=center, minimum height=6mm, font=\small},
  llm/.style={rectangle, rounded corners, draw, fill=gray!28,
              text width=6.6cm, align=center, minimum height=6mm, font=\small},
  sub/.style={rectangle, rounded corners, draw, fill=gray!28,
              text width=1.72cm, align=center, minimum height=6mm, font=\footnotesize},
]
\node[det] (n1) {\faCode~Setup: provenance graph, baseline, orientation};
\node[sub, below=8mm of n1, xshift=-2.35cm] (p) {\faBrain~Planner};
\node[sub, right=3mm of p] (q) {\faBrain~Query};
\node[sub, right=3mm of q] (a) {\faBrain~Analyst};
\node[draw, dashed, rounded corners, fit=(p)(q)(a), inner sep=2.2mm,
      label={[font=\footnotesize]south:{investigation loop: several rounds,
      \faCode~no-fabrication guard}}] (loop) {};
\node[llm, below=10mm of loop] (r) {\faBrain~Reviewer: verdict; findings with
      behaviour, intent, \attack{}};
\node[llm, below=of r] (w) {\faBrain~Writer: host-agnostic condition + Sigma rule};
\node[det, below=of w] (g) {\faCode~Gate: execute rule on attack and benign hosts};
\node[det, below=of g] (s) {\faCode~Share: indicator package + intent package};
\draw[-{Stealth}] (n1) -- (loop);
\draw[-{Stealth}] (p) -- (q);
\draw[-{Stealth}] (q) -- (a);
\draw[-{Stealth}] (a.north) .. controls +(up:5mm) and +(up:5mm) .. (p.north);
\draw[-{Stealth}] (loop) -- (r);
\draw[-{Stealth}] (r) -- (w);
\draw[-{Stealth}] (w) -- (g);
\draw[-{Stealth}] (g) -- (s);
\draw[-{Stealth}] (g.east) .. controls +(right:9mm) and +(right:9mm) ..
  node[midway, right, font=\footnotesize, align=left] {retry\\$\times$3} (w.east);
\end{tikzpicture}
\caption{SHARP. \faCode{} marks deterministic steps, \faBrain{} marks
language-model agents.}
\label{fig:pipeline}
\end{figure}
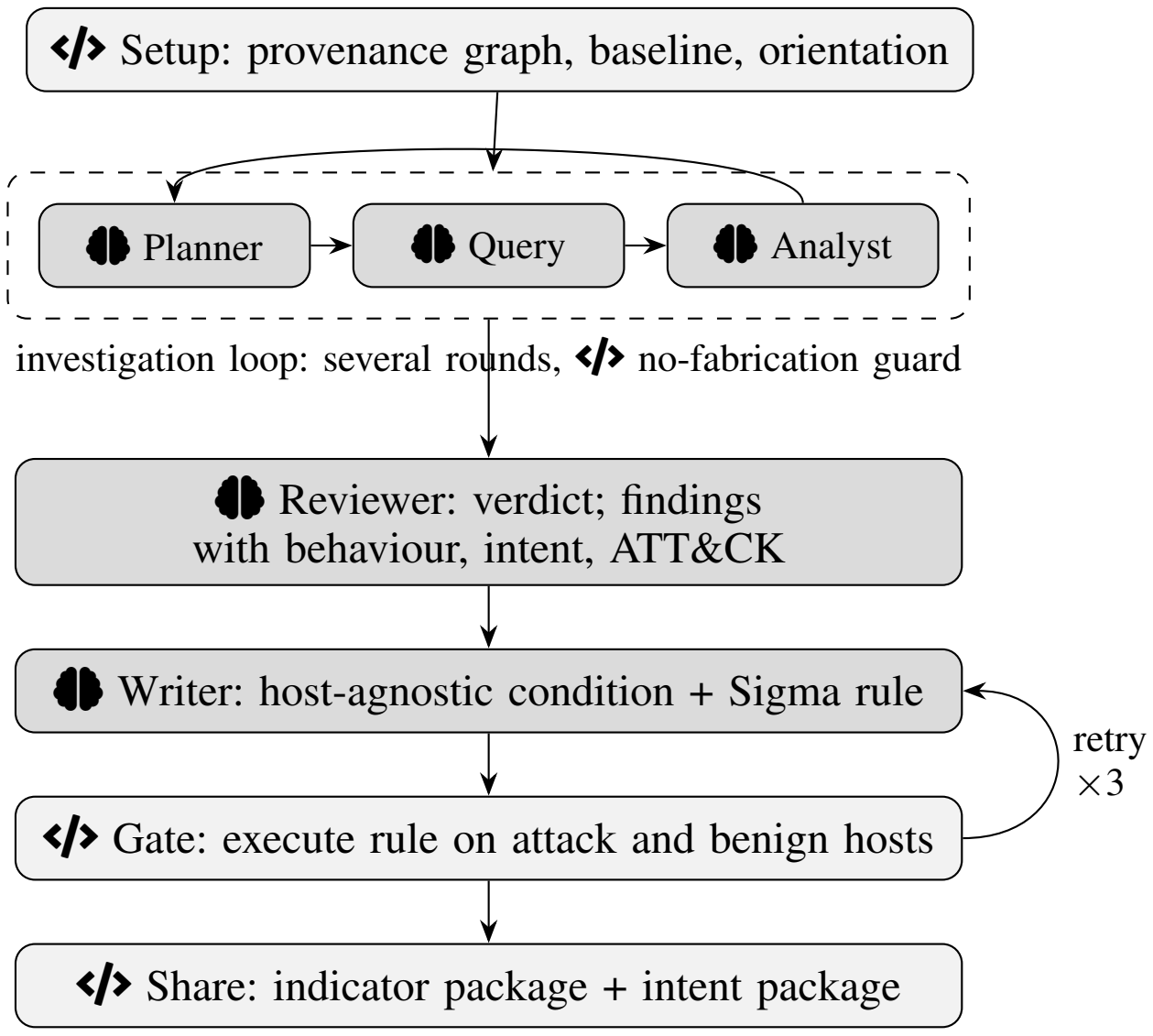

SHARP's design principle of SHARP is to assign open-ended analytical work to language-model agents and verify their output with deterministic code. A team of four agents investigates one compromised host and identifies the attacker's behaviours. A fifth agent, the Writer, rewrites each behaviour as a detection rule that contains no host-specific artefacts, and a deterministic gate accepts or rejects each rule by running it against real telemetry. The output is a small set of shareable rules, each tagged with its inferred intent and MITRE \attack{} technique. The rules are bundled into two packages (defined below): an indicator package of exact values and an intent package of behavioural rules. The pipeline (Fig.~\ref{fig:pipeline}) is dataset-agnostic. A single profile object declares each dataset's column and event-type names, and no other part of the approach refers to a particular dataset.

The pipeline consists of two kinds of steps. A \emph{deterministic} step is ordinary code. It produces the same output for the same input, and involves no language model.
An \emph{agent} is a component that uses a language model in one fixed role, such as proposing a hypothesis or writing a query. It acts on its environment: the queries it writes run against the event database, a local SQL database that holds the host's raw telemetry as one events table, and the returned rows determine what to test next. The deterministic steps are not agents. They prepare the agents' input, guard their output and measure the result. The agents supply only the parts that require open-ended reasoning. Every pass or fail decision, and every number reported in this paper, is produced by deterministic code.

The setup step is deterministic. It is needed because the telemetry of a single host far exceeds the context window of most language models. A source host in the datasets used here has about 1.2 million events. At roughly thirty tokens per event, that is about thirty-six million tokens, more than two thousand times the sixteen-thousand-token context the self-hosted models run with. The setup step therefore condenses the host into three artefacts. The \emph{provenance graph} links each process to the processes, files and addresses it touched. The \emph{orientation} summarises the host's activity and marks which processes and network addresses are new relative to a benign recording of the same kind of host. The \emph{baseline} is a short summary of that normal activity, which gives the agents a reference for what is ordinary.
No agent reads the logs directly. Everything beyond these summaries is reached
through queries, each of which returns a fixed maximum number of rows selected by the
agents' own hypotheses.

The graph is built with three grouped SQL queries over the host's events (process to process, process to network endpoint and process to file) plus a fourth for registry writes on Windows, and only the orientation step reads it. The baseline is built once per dataset from a benign trace, with five grouped queries that list the most frequent processes, parent-child pairs, network destinations, file-path families and registry keys. It serves two purposes. First, the orientation marks as new and lists, first, each process and network destination on the investigated host whose name is absent from the baseline. Second, an extract of its text is given to the agents as a reference for what is ordinary. The orientation is given to the Planner in every round, and the Planner takes from it the names it puts into hypotheses. All three artefacts are small relative to a model's context window, at about one to two thousand tokens each. Section~\ref{sec:method} reports in more detail about the sizes, token counts and call counts measured on the datasets used here.

The investigation uses four agents, each with a single defined task, and runs for four rounds. The number of rounds is a fixed budget. With at most three hypotheses per round, it limits an investigation to twelve queries and a predictable cost. We did not vary the number of rounds. In each round, a \emph{Planner} reads the orientation, the baseline extract and the eight most recent observations, and proposes one to three prioritised, falsifiable hypotheses. A \emph{Query} agent turns each hypothesis into one SQL query over the events table. Grouped and summary queries are allowed, and a query returns at most 50 rows. An \emph{Analyst} reads the returned rows, with empty columns removed and long values truncated, alongside the baseline extract. It rates risk and confidence and extracts possible indicators, which must appear verbatim in the rows. A deterministic guard then discards any extracted entity that is absent
from the host's data. This is the no-fabrication guard. Moving such a rule from the
prompt into code follows the pattern that recent production work
describes as \emph{prompt contracts} \cite{freitas2026dtda}. The rounds are
sequential and planner-driven, since what the Analyst finds in one round shapes what
the Planner tests in the next. After the final round, a \emph{Reviewer} issues a
verdict and records, for each validated finding, the behaviour, a one-line
intent, and the \attack{} tactic.

The agents keep no memory of their own, and each call starts from its prompt alone. The only shared memory is the list of observations the pipeline code maintains, with one entry per tested hypothesis. An entry holds the hypothesis, the query, the number of rows returned, the Analyst's risk and confidence ratings, its one-line summary and the indicators it kept. The Planner and the Reviewer read the eight most recent entries. The Analyst reads only its own hypothesis, query and rows. No agent communicates with another directly. All information passes through this list and the code that calls the agents.

A \emph{package} is the unit of intelligence the system shares with other
defenders, and two packages are built from the findings. The
\emph{indicator} package is the set of exact artefact values the investigation
surfaced (external addresses, file and process names), with any value that also
appears on a benign host removed. The \emph{intent} package holds, for each
finding, the behaviour with its intent and \attack{} tactic and technique,
together with a host-agnostic behavioural rule produced by the Writer. That rule is a Boolean
condition over generic event columns that names no specific host, file or
address, and it comes with an equivalent Sigma rule \cite{sigmahq,schwartz2025llmcloudhunter}. Figure~\ref{fig:artifact} shows one intent
package. The intent is meant as the durable layer of the package. The executable rule can be evaded by a change of network port, whereas the intent names the goal, so a new rule could be written from it once the port changes. We did not test writing rules from the intent alone.

\begin{figure*}[t]
\centering\small
\fbox{\parbox{0.93\linewidth}{
\textbf{One shared package} (the intent package for a single finding).\\[2pt]
\emph{Behaviour:} a process beacons to an external address on port 8080 with
regular small messages.\\
\emph{Intent, \attack{}:} Command and Control; T1071, Application Layer Protocol.\\
\emph{Detection} (a condition over the event table, evaluated host by host):\\
\texttt{object='FLOW' AND action='MESSAGE' AND prop\_dest\_port='8080'}\\
\texttt{\quad AND prop\_dest\_ip NOT LIKE '<internal ranges>'}\\
\emph{Sigma:} the same selection expressed in Sigma, with a filter that excludes
the internal ranges.\\
\emph{Four-column result:} self 410, renamed 410, second victim 159, held-out hosts 0.
}}
\caption{What the system shares for one finding. The detection names no address or
file, so it survived the attacker renaming its tools. The indicator package,
shared separately, would instead list the exact address \texttt{53.192.68.50:8080}
and the payload file name, which the four-column test shows to be brittle. The internal ranges are the one environment-specific value in the rule, a leak Section~\ref{sec:limitations} discusses.}
\label{fig:artifact}
\end{figure*}

The gate is a simple check that every proposed rule must pass before it is shared. It exists because the models propose many rules that do not separate attack from benign activity, and it involves no language model. The gate counts the rule's matches on the attacked host, on the matched benign host and on the 47 other benign hosts recorded in the same subnets. It rejects the rule if it matches nothing on the attack, if its benign count reaches a quarter of its attack count, if it matches more than half of all events, if it matches on any of the other 47 benign hosts, or if it contains a literal address, which would make it an indicator rather than a behavioural rule. A rejected rule goes back to the Writer with the reason, for up to three attempts (the rule in Fig.~\ref{fig:artifact} passed). A rule that passes is silent on these hosts. The performance of accepted rules on hosts excluded from the validation gate is evaluated in  Section~\ref{sec:method}. The following pseudocode presents the complete validation procedure.

\begin{lstlisting}
for attempt = 1 to 3:
    rule <- Writer(behaviour, tactic, feedback)
    A <- matches of rule on the attack host
    B <- matches of rule on the matched benign host
    if rule contains a literal address:   feedback <- not host-agnostic
    else if A = 0:                        feedback <- fires on nothing
    else if B >= A / 4:                   feedback <- not discriminating
    else if rule matches on any
            other benign host:            feedback <- noisy on benign hosts
    else if A > half of all host events:  feedback <- too broad
    else: accept the rule and stop

after three failed attempts: reject the rule
\end{lstlisting}

\section{Evaluation methodology}
\label{sec:method}

The experiment has two parts. In the first, the system of Section~\ref{sec:system} runs on the attacked host with no knowledge of the attack and produces its rules. The investigation extracts the findings with their intent and technique, the Writer turns each finding into a condition over the event table and an equivalent Sigma rule, and the gate keeps or rejects it. In the second, each kept condition is applied unchanged to four \emph{traces} (recordings of one host's activity), and the number of events it matches in each trace is counted. Only the condition is executed. The Sigma text is its shared form, not a second detector. The four traces become the four columns of the results table:

\begin{itemize}[nosep]
\item \emph{self}, the source host, which shows whether the rule fires on the
  attack;
\item \emph{mutated}, a copy of the source host with the attacker's artefacts
  rotated, which simulates the same attack run with fresh names. On ProvSec the
  rotation is fully generic, covering external IPs and paths under the
  temporary directories. On OpTC it rotates the documented attacker-chosen
  names, which is partly derived from ground truth and reported as such, since
  it simulates the attacker's own choice of fresh names;
\item \emph{second victim}, a different host struck by the same campaign,
  which tests whether the shared detection catches the next
  victim;
\item \emph{held-out benign}, 50 benign hosts from two other subnets that the gate never used, called the held-out hosts below, so a match there is a genuine false positive. Twenty-four of them were recorded on two days, so the counts cover 74 traces, and those 24 also supplied the baseline (Section~\ref{sec:datasets}). The 48 hosts the gate compares against are not counted here, because a rule that matched on them was rejected and their zero says nothing about the rules.
\end{itemize}

A durable and shareable detection triggers on \emph{self}, keeps its coverage on the
mutated copy, transfers to the second victim, and stays silent on the held-out
hosts. An indicator is expected to be precise on \emph{self} and to lose
coverage under mutation and on the second victim. A behavioural rule keeps coverage only to
the extent that it relies on something the mutation does not change. Using only
held-out traces for the transfer test follows the guidance against data snooping of
\cite{arp2022dosdonts}.

The two datasets (Section~\ref{sec:datasets}) go through the four-column test.
Detection outcomes are counted directly and need no ground truth. The intent and
tactic labels on each finding are treated as descriptive context. Their accuracy
is reported in Section~\ref{sec:intentscore}, but the paper's claims rely more on the detection outcomes than on the labels themselves. The number of rounds, the hypotheses per round and the two gate thresholds were fixed before the recorded runs and were not tuned to the results.

We run the pipeline with five language models, which we call the model panel: two closed cloud-hosted models (\texttt{claude-haiku} and the larger
\texttt{claude-sonnet}) and three self-hosted
open-weight models on a single RTX 4090, two Gemma 4 models that write out their
reasoning (\texttt{gemma4:e4b} and \texttt{gemma4:12b}) and one terse instruct model that answers directly (\texttt{phi4}). Each model runs the whole pipeline by itself, filling every agent role, so the panel compares complete runs and does not mix models across roles. Every model was run for ten fresh investigations of each of the four sources, the three ProvSec scenarios and the OpTC source host, at temperature 0.1 where the API accepts the setting. The \texttt{claude-sonnet-5} API rejects the setting during the experiments, so that model ran at the provider's default (model tags \texttt{claude-haiku-4-5-20251001}, \texttt{claude-sonnet-5}, \texttt{gemma4:e4b}, \texttt{gemma4:12b} and \texttt{phi4:latest}, the last three served through Ollama). The artefacts are available as described at the end of the paper.

\paragraph{\textbf{Setup sizes and cost}} On the OpTC source host (1.2 million events) the provenance graph has about 1,500 nodes and 1,800 edges and is built in under two seconds. The baseline is about 100 lines, or about 1,700 tokens, and the orientation is 59 lines, or about 1,300 tokens. The Planner reads the first 4,000 characters of the baseline (its scoring rules and process lists), and the Analyst and Reviewer read the first 3,000. The whole baseline is used to mark what is new in the orientation. The first prompt to the Planner is 3.5k tokens on \texttt{claude-haiku} and 4.6k on \texttt{claude-sonnet}, whose tokeniser counts the same text about a third higher. The largest prompts go to the Analyst, which reads up to 50 rows of query results. In the recorded investigations the largest Analyst prompt was 13k tokens on \texttt{claude-haiku} and 25k on \texttt{claude-sonnet}. The difference comes mostly from the rows each investigation's own queries returned. The self-hosted models run with a 16k-token window, and no prompt sent to them exceeded it. The largest was 15.7k tokens (\texttt{phi4} on OpTC). The seven recorded OpTC investigations used 27 to 37 model calls and 68k to 208k input tokens each.

\section{Results}
\label{sec:results}
Section~\ref{sec:optc} addresses RQ1 and RQ2, what the system produces and how
durable and shareable its output is compared with the indicators from the same
investigations. Sections~\ref{sec:baselines} and~\ref{sec:sigma} place that
result against non-generative alternatives, and Section~\ref{sec:panel} addresses
RQ3. The remaining subsections justify the engineering choices and report label
accuracy, variance, and cost.

\subsection{Durability and transfer on the red-team campaign}
\label{sec:optc}

The rules are generated from one host, the source host, which is the campaign's first victim. Every detection is then evaluated on data the rules were not written from: the second victim of the same campaign (to which the red team gave a different payload name), the 50 held-out hosts, and a mutated copy of the source host. Across the 50 OpTC investigations of the model panel (ten per model, Section~\ref{sec:method}) and the first recorded \texttt{claude-haiku} investigation, the gate passed 35 rules. Counting a condition once when a model wrote the same text in two of its runs leaves 28 distinct rules (Table~\ref{tab:panel} gives the panel's split by model, 33 passed and 26 distinct, and the first recorded investigation adds 2 more). Of these 28, 17 select different sets of events, since some differently worded rules match exactly the same rows. No two models wrote an identical rule, but two of the 17 behaviours were found by more than one model, and the command-channel beacon by three. The indicator package from the same investigations is evaluated for contrast.

\begin{figure*}[t]
\centering
\includegraphics[width=0.98\linewidth]{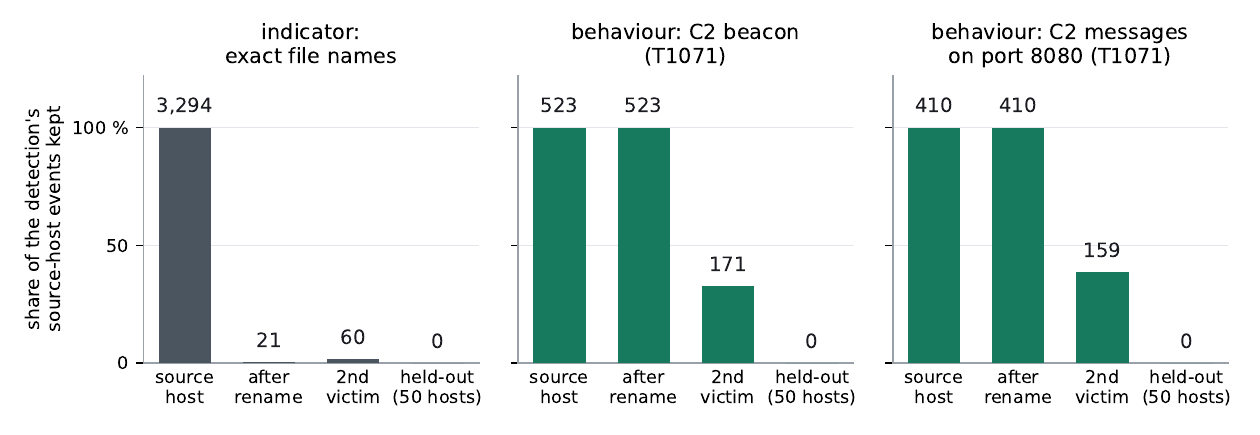}
\caption{Durability and transfer of three shared detections: one per panel, run unchanged on the four scenarios. Bar heights are the share of the detection's own source-host events that each scenario keeps, so the source-host bar is always 100 per cent; printed numbers are raw event counts. The fourth scenario is the 50 held-out hosts of Section~\ref{sec:method}.}
\label{fig:survives}
\end{figure*}

Figure~\ref{fig:survives} shows three representative detections, one indicator package and two behavioural rules, chosen to make the contrast visible. The indicator collapses under the rename, whereas the behavioural rules persist. Each
bar gives the number of events the detection matches on one trace.
The indicator package and the port rule come from \texttt{claude-haiku}
investigations, and the beacon rule was found independently by
\texttt{gemma4:12b}, \texttt{gemma4:e4b}, and \texttt{claude-sonnet}. The
indicator package, taken from the first recorded \texttt{claude-haiku} investigation, matches 3,294 events on the source host, drops to 21 when the attacker renames the files (the remaining matches come from a second dropped file that the mutation does not rename), and matches only 60 events on the second victim. The two behavioural rules keep their full coverage under the rename and transfer to the second victim. None of the three fires on the held-out hosts.

Table~\ref{tab:survival} reports all 28 rules that passed the gate, every gated rule from the panel's 50 OpTC investigations, ten per model, and from the first recorded \texttt{claude-haiku} investigation. Every rule survives the rename, as it must. The Writer is told to name no file or address, and the gate rejects literal addresses, so a gated rule cannot depend on the values the mutation changes. The tests that can fail are the other two. Of the 28 rules, 24 catch the second victim, and 20 also survive a change of the destination port. All eight rules that break are Command and Control rules that rely on the port.
The matches are mostly attack events. On the source host, 27 of the 28 rules match events that the step filters described below attribute to the attack at least 93 per cent of the time. The exception is the rule that embeds the victim's user name, at 75 per cent. On the second victim, 21 of the 24 transferring rules match attack events at least 90 per cent of the time. The other three match between 4 and 16 events there, of which between a quarter and four fifths are attack events.
The 28 rules are not 28 independent results. Several are different wordings of the same behaviour, and they reduce to 17 behaviours. Counting a behaviour as passing only when every wording of it passes, 14 of 17 reach the second victim, 13 of 17 survive the port change, and 6 of 17 are silent on the held-out hosts. By what they key on, the rules are of three kinds. Eleven key on an external flow on port 8080, 23 on execution or file activity under a temporary directory, often with an external flow (the kinds overlap), and one on inbound connections to an administration port. The first and third kinds are network artefacts, one level above addresses on the pyramid. Only the second is a behaviour in the sense the introduction uses.

The precision result is the held-out row. On the 50 held-out hosts, 13 of the 28 never fire, and the other 15 fire on one to six hosts each, 136 events in all. 26 of the 50 hosts are fully unseen, with no part of their data in the baseline. On those hosts, 13 rules fire, with 89 events on two hosts, and the remaining 47 events fall on hosts whose earlier trace fed the baseline. Of the 15 rules that fired, 13 fire on only two hosts where the Windows disk-cleanup helper runs from a temporary folder. One fires on six hosts because it embeds an ephemeral port and counts loopback traffic from browser automation on that port as external. One fires on one host where a cloud-storage client launches scripts. How much of this is acceptable depends on how the rule is used. A rule wired into automated alerting must be near-silent, whereas a rule shared as a hunting lead is run once over the recipient's telemetry, where a few false positives cost an analyst minutes and a true match surfaces the campaign. SHARP's output is closer to a hunting lead than to a production-ready detection rule.

The four rules that miss the second victim describe things that happened only on the first victim. Three match scripts run from a temporary directory and one matches a remote desktop connection from outside the network, and none of these happened on the second host. The rules that transfer match what the campaign did on both hosts, the command channel on port 8080 and the payload running from a temporary directory with an external connection. Whether such a rule is correct but untested, or should not have been extracted at all, cannot be told from one further host.

The indicator package is the lowest layer of the pyramid, the exact file names and addresses the investigation found, shared as they are. It breaks under the rename, though not always completely. Of the 39 OpTC investigations in the panel whose package could be tested, ten packages match nothing at all on the renamed copy, and a typical package keeps about 40 per cent of its matches. What it keeps comes from values the rename does not touch, such as a second dropped file; two packages made only of such values keep everything. On this campaign, a shared list of exact names and addresses loses most of its matches once the attacker renames a file or moves a server, and what little it finds on the second victim comes from the few values the campaign reused there.

\begin{table*}[t] \centering\footnotesize \begin{tabular}{lcc} \toprule & behavioural rules & indicator package \\ & (all 28) & (exact names) \\ \midrule catches the second victim & 24 of 28 & weakly (60 events) \\ still triggers after the attacker changes the command port & 20 of 28 & unchanged (no port in the package) \\ silent on the 50 held-out hosts (74 traces) & 13 of 28 & yes (0 events) \\ held-out hosts a firing rule reaches & 1 to 6 (15 rules, 136 events in all) & -- \\ check: still triggers after the attacker's names are rotated & 28 of 28 (the rules name none of them) & 0 events in 10 of 39 runs \\ \bottomrule \end{tabular}
\caption{All 28 behavioural rules against the indicator package from the same investigations. The last row serves as a validation check, since the rules do not reference any of the rotated values. Each cell is a deterministic event count, and the two held-out rows are measured on the 50 held-out hosts. No rule fires on the 48 benign hosts the gate compares against, because the gate rejects any rule that does.} \label{tab:survival} \end{table*}

A rule built on a specific port is more durable than one relying on an exact file name, although it remains dependent on a particular network attribute. Durability can therefore be assessed in terms of the modifications an attacker must make to evade a rule. Renaming is easy to automate and defeats
most of the indicator package. Changing the port is similarly straightforward and defeats eight of the twenty-eight behavioural rules, while abandoning the behaviour defeats the remaining rules.

These conditions represent proposed detections intended to support threat hunting and further refinement before operational deployment. Most are relatively coarse, focusing on process execution or file activity in temporary directories, often associated with external network connections. Such patterns provide a basis for threat hunting, although their specificity and dependence on environment-specific attributes require further assessment. Two Command and Control rules embed an ephemeral port (a short-lived port number assigned to a connection), which an analyst would typically remove during rule refinement. One of these rules also produces matches on the held-out benign hosts.

On the ProvSec dataset, the outcome depended on the scenario. We conducted ten fresh investigations per source with \texttt{claude-haiku}. Scenario 07 (Redis) was the most productive, with one to three gated rules per run (mean 2.4) spanning six tactics, Collection, Credential Access, Defence Evasion, Discovery, Execution and Exfiltration. Scenario 03 (Ghostscript) yielded zero or one rule per run (mean 0.6), and scenario 02 (Apache) yielded zero to two (mean 0.6). On ProvSec, the benign traces of all eleven scenarios are among the hosts the gate compares against, so a rule that passed the gate is silent on them by design, and ProvSec has no held-out false-positive figure. The held-out result above is for the Windows campaign only.

A second durability test uses a vendor patch in place of a constructed mutation. ProvSec scenarios 02 (CVE-2021-41773) and 09 (CVE-2021-42013) are the same Apache path-traversal attack, conducted before and after the vendor's incomplete fix, which changed the exploit path. The three gated rules from scenario 02, run unchanged on scenario 09, all triggered on the patched-variant attack, and none triggered on its benign trace. The change to the attack resulted from the vendor's intervention and was independent of this study, thereby complementing the OpTC rename experiment.

The rules also cover only part of the attack. The red team's log lists ten steps on host 0051. Matching each rule against the events of each step (one filter per step, anchored on the documented file names, addresses and commands), the rules cover four, the arrival and running of the payload, its command channel, its persistence, and the attacker's remote desktop sessions. Three steps are in the telemetry and no rule reaches them, the injection into \texttt{lsass}, the reconnaissance commands and the creation of an administrator account. The other three leave no events to match. Two of the three misses have an identifiable cause. The Writer's list of columns lacks thread fields, so an injection rule could not be written, and no hypothesis in the recorded investigations asked about the shell commands. The indicator package covers three of the ten steps.

\subsection{Comparison against non-LLM baselines}
\label{sec:baselines}

We compare the generated behavioural rules against three deterministic alternatives. The first and the third are run through the four-column test, and the second is a single count on the attacked host.

The first is indicator sharing in the style of MISP \cite{misp} or STIX \cite{stix}, in which the exact values found are shared as exact-match rules without any external feed. The curated variant is the investigation's own indicator package, which is precise and loses coverage under mutation as shown in Section~\ref{sec:optc}. The naive variant takes every value on the host that is absent from the baseline, without any investigation, and is non-specific. On OpTC it yields 29 mostly legitimate rare executables that trigger broadly on the second host (6819 matches) and barely decline under mutation.

The second is anomaly detection in its simplest form, in which nothing is trained, and a process is flagged when its name does not appear in the baseline. On the OpTC attack host, this detector raises 30 process alerts, of which only a few belong to the attack and the remainder are rarely used benign software. The detector is automated but imprecise, leaving the analyst with a backlog to triage. The system's intent package, by comparison, emits a small number of \attack{}-tagged rules per investigation, and the 28 pooled rules all match zero times on the matched benign host, although the gate requires only that the benign count stays under a quarter of the attack count and that there are no matches on the other 47 hosts.

The third is a set of community rules, which asks what a defender who omits the investigation and deploys public rules for the same techniques would observe. We took eleven public rules from SigmaHQ \cite{sigmahq}, MITRE CAR \cite{mitrecar} and OTRF \cite{otrf}, selected by hand to cover the techniques the generated rules target (including credential access, injection, discovery, persistence, and command and control), translated each to the event schema by hand and ran them through the same four-column test on OpTC. Nine of the eleven trigger on the attack and eight reach the second victim, but none is clean on the benign hosts. Every triggering rule also alerts on at least 23 of the 48 benign hosts, and a rule referencing \texttt{lsass}, the Windows process that holds credentials in memory, triggers on all 48. Supplying the network rule with the environment's internal address range, the one configuration mismatch found, does not change this. Subjected to the same gate, none of the eleven would survive, since the gate rejects a rule that matches on any of the benign hosts. The two rule sets trade off coverage and precision in opposite ways. The community injection rule detects the attacker's single injection into \texttt{lsass}, and the discovery rule matches five of the fourteen reconnaissance commands and seven of the account-creation commands, although both rules trigger on nearly every benign host. The rules from our system are silent in this environment and cover less of the attack. Of the four approaches, only the gated behavioural rules combine durability, transfer and a low held-out false-positive volume with full automation, while the community rules are the only ones that reach the injection.

\subsection{Coverage and portability against community rules}
\label{sec:sigma}

A defender can already obtain detections for many techniques from public repositories, of which SigmaHQ \cite{sigmahq} is the largest. It is a community-curated set of rules in a portable YAML format. By design, each rule targets a specific log source and, usually, a specific operating system, because Sigma is compiled for a particular backend and data source. This section examines how that design covers the techniques SHARP produces, and where the generated behavioural rules sit relative to it.

For each of the 28 distinct \attack{} techniques carried by a gated rule in the recorded runs on either dataset (a count unrelated to the 28 OpTC rules above), we counted the SigmaHQ rules tagged with it over the maintained \texttt{rules} and \texttt{rules-threat-hunting} trees (3,282 rules), and recorded each rule's log source and target operating system (Table~\ref{tab:sigma}). The 28 techniques come from the gated rules of both datasets, and seven of them, including T1059, T1547 and T1071 among those tabulated, were carried by gated rules on both the Linux and the Windows telemetry. Twenty-seven of the 28 are covered by at least one rule. The remaining one, T1562 (Impair Defenses), for which the system generated a gated rule, has no SigmaHQ rule tagged with it.

\begin{table*}[t]
\centering\footnotesize
\begin{tabular}{lrrrr}
\toprule
technique & SigmaHQ rules & log sources & OS-bound & literal artefact \\
\midrule
T1059 Command/Scripting    & 352 & 24 & 347 & 43 \\
T1003 Credential Dumping   & 145 & 21 & 136 & 30 \\
T1547 Autostart            &  54 &  8 &  53 &  8 \\
T1204 User Execution       &  46 & 10 &  42 & 13 \\
T1071 Application-Layer C2 &  48 &  8 &  25 & 34 \\
\midrule
all 27 covered techniques  & 1377 & up to 24 & 1222 & 210 \\
\bottomrule
\end{tabular}
\caption{SigmaHQ coverage of the techniques carried by this system's gated
rules, drawn from both datasets, over the \texttt{rules/} and
\texttt{rules-threat-hunting/} trees. ``Literal
artefact'' counts rules matching a hash, URI, user-agent, or literal network
destination (a lower bound).}
\label{tab:sigma}
\end{table*}

Two properties follow from the design of the format. First, a technique is covered by many rules across many log sources. The 27 covered techniques draw 1,377 rules, and Command and Scripting (T1059) alone is covered by 352 rules across 24 log sources. Second, 1,222 of the 1,377 rules (89 per cent) specify a single operating system, so a rule written for Windows does not run on the Linux telemetry. No single rule runs unchanged across operating systems over a generic endpoint schema.

The generated rules complement this design. Each is a single behavioural condition over a generic event schema that the dataset profiles make executable on both the Linux (ProvSec) and the Windows (OpTC) telemetry. No rule generated on one dataset was run on the other, so the portability is one of form only. Technique T1071 (application-layer command and control) illustrates the contrast. Of its 48 SigmaHQ rules, 34 match a literal artefact, such as the tool names \texttt{plink.exe} and \texttt{socat.exe}, a URI substring or a list of malware user-agent strings, and none of them runs on the OpTC endpoint telemetry, which contains no proxy logs and did not involve those tools. The rule that this system generated for T1071 triggers on the OpTC command-and-control activity, survives artefact rotation and reaches the second victim (Section~\ref{sec:optc}). This comparison concerns the form of the rules, not their quality. Curated SigmaHQ rules are precise in ways that an autonomously generated proposal is not. Covering a technique with the community format requires many narrow rules, each specific to a log source and an operating system, whereas the generated behavioural rule expresses the technique once over a generic schema. The literal-artefact count is a lower bound (Table~\ref{tab:sigma}), and the campaign-specific, indicator-heavy emerging-threats tree is excluded.

\subsection{Comparison across models}
\label{sec:panel}

This section addresses RQ3: the degree to which the outcome varies across the five models of Section~\ref{sec:method}. Table~\ref{tab:panel} reports, per model, the number of rules that passed the gate on each dataset over 40 investigations (30 on ProvSec and 10 on OpTC), how many of them are distinct, how many OpTC runs reached the second victim, and the time per run.

\begin{table*}[t]
\centering\footnotesize
\begin{tabular}{llrrrr}
\toprule
model & kind & ProvSec rules (distinct) & OpTC rules (distinct) & OpTC runs reaching victim & minutes per run \\
\midrule
\texttt{claude-haiku} & cloud            & 36 (27) & 12 (10) & 8 of 10 & 1.8 \\
\texttt{claude-sonnet} & cloud           & 33 (25) & 8 (7)   & 7 of 10 & 3.0 \\
\texttt{gemma4:e4b}   & local, reasoning & 21 (18) & 7 (4)   & 6 of 10 & 5.5 \\
\texttt{gemma4:12b}   & local, reasoning & 16 (11) & 6 (5)   & 6 of 10 & 12.2 \\
\texttt{phi4}         & local, terse     & 3 (2)   & 0 (0)   & 0 of 10 & 2.7 \\
\bottomrule
\end{tabular}
\caption{Model panel: rules that passed the gate per model, over 30 ProvSec investigations (three scenarios, ten each) and 10 OpTC investigations; the victim column counts OpTC runs whose rule fired on the second victim. ``Distinct'' counts a condition once when the same model wrote the same text in two runs; no two models wrote an identical rule. Minutes per run is the mean investigation time over the recorded state files; the panel's own timings cover investigation and rule writing together and are not comparable. \texttt{claude-sonnet-5} ran at the provider's default temperature, the others at 0.1.} \label{tab:panel} \end{table*}

The models differ mainly in the number of rules they yield. \texttt{claude-haiku} passed 48 rules over its 40 investigations (36 on ProvSec and 12 on OpTC) and reaches the second OpTC victim in eight of ten runs. The larger \texttt{claude-sonnet} passed 41 rules (33 and 8) and reaches the second victim in seven of ten runs. The two cloud models therefore perform similarly. The ordering on ProvSec is the same, with the cloud models producing at least one rule in most runs, the Gemma models in about half of the runs, and \texttt{phi4} almost never. \texttt{gemma4:e4b} passed 28 rules (21 and 7) and reached the second victim in six of ten runs, while running on a single consumer GPU at about five minutes per investigation. This puts a self-hosted open-weight model within the same range of durability and transfer, on a small number of rules, with telemetry staying within the defender's environment. \texttt{gemma4:12b} passed 22 rules (16 and 6) and reached the second victim in six of ten runs, taking about twice as long because it writes a longer chain of reasoning.

The terse instruct model \texttt{phi4} is fast but yields almost nothing shareable. It produced three gated rules across forty investigations and none on OpTC, where its indicator package was not testable in any run. On this task, rule yield tracked how far the model investigated.

The \texttt{phi4} failures lie in query formatting, not in targeting. The model selects the correct entities from the orientation but writes its path-anchored queries with doubled backslash escaping, so the patterns match nothing. The same query with single backslashes returns the several thousand events of the process it was hunting. With almost no rows returned, its Reviewer concludes inconclusive in 33 of 40 investigations, and at the rule-writing stage it embeds a literal IP address in 30 of its 50 proposals despite the gate's corrective feedback. The Gemma models run through the same local inference path and produce no errors, so the gap is in the model, not the harness. A deterministic query-normalisation step or per-model prompt examples would likely recover much of the loss.

The comparison does not isolate the cause of the differences between models, which differ in vendor, training and answering style at once. The difference cannot be attributed to any single factor, and in particular parameter count. The comparison shows an association between how far a model investigates and how many transferable rules it yields. It also shows that the approach does not depend on a cloud model, and that cloud models mainly find more rules. Per model, the OpTC rules fall within a similar range. All survive the rename. The port change is survived by 8 of 12 (\texttt{claude-haiku}, counting the 10 distinct panel rules of Table~\ref{tab:panel} plus the 2 from the first recorded investigation), 3 of 7 (\texttt{claude-sonnet}), 5 of 5 (\texttt{gemma4:12b}) and 4 of 4 (\texttt{gemma4:e4b}). The second victim is reached by 9 of 12, 7 of 7, 5 of 5 and 3 of 4, respectively, and 3 of 12, 5 of 7, 3 of 5 and 2 of 4 are silent on the held-out hosts.

\subsection{Component ablations}
\label{sec:ablations}

Here, we test the design choices of the gate and the investigation loop one at a time, holding everything else fixed. Each item names the choice, the alternative that was run, and what was measured or observed:

\begin{itemize}[nosep] \item \emph{Gate against no gate}: some ungated first-attempt rules triggered almost as often on benign as on attack data (worst case 186 against 180, \texttt{gemma4:12b} on ProvSec scenario 02), whereas rules that passed the gate did not. Across the panel's 200 investigations, the gate rejected 294 of 436 proposals, where a proposal is a finding's final rule after up to three Writer attempts and retries are not counted separately. Of the rejected proposals, 122 contained a literal IP address, 105 matched nothing, 51 did not separate attack from benign on the matched host, and 16 matched nothing on the matched benign host but matched on other benign hosts; \item \emph{Multi-host gate against single-host gate}: in the recorded runs the 16 proposals above passed the matched-host check and were rejected only by the check on the other benign hosts; \item \emph{Name redaction in the intent package}: removing artefact names from the behaviour text handed to the Writer (\texttt{claude-haiku}, three OpTC findings, five repeats each) raises the gate-pass rate from 5 of 15 to 15 of 15 and mutation survival from 0 to 15 of 15, because the Writer otherwise anchors the rule on the indicator; \item \emph{Intent given to the Writer or withheld}: supplying the Writer with the finding's tactic, rather than withholding it, did not affect the gate-pass rate (26 of 74 in both cases, and 61 of the 74 findings receive the same verdict with and without the label), so the intent label is descriptive metadata without directly influencing detection; \item \emph{Planner breadth}: in one paired run on ProvSec scenario 07, restricting the planner to a single hypothesis per round lowered a true detection from a compromised verdict at 0.82 to an inconclusive verdict at 0.45. This is a single run and an indication rather than a measurement; \item \emph{Planner repair}: two small repairs recover investigations that otherwise make no progress when queries return zero rows, namely a refiner that retries a failed or empty query with broader filters, and a step that removes the formatting markers that some models place around their SQL. \end{itemize}

\subsection{Intent labelling}
\label{sec:intentscore}

Each finding is assigned an \attack{} tactic, and for the ProvSec scenarios these labels are evaluated against CVE tactic keys derived from the published CVE descriptions before development of the scorer. Tactic recall for \texttt{claude-haiku} is 0.23 and precision is 0.32, with all other evaluated models, including the larger cloud model, achieving lower scores. Recall is partly constrained by the reference labels because every CVE includes Initial Access, a stage that is rarely observable in post-compromise host telemetry. Consequently, the assigned tactics reflect behaviours supported by the available telemetry and do not reconstruct the full attack sequence. The ablation analysis in Section~\ref{sec:ablations} further shows that providing the tactic to the Writer does not change the gate-pass rate, positioning intent labels as descriptive and human-verifiable metadata while detection outcomes remain the basis of the system evaluation. Technique identifiers are not scored, and tactic accuracy is evaluated only on ProvSec. The \attack{} annotations associated with the generated rules should consequently be treated as analyst-facing metadata that requires independent verification before operational use.

\subsection{Variance}
\label{sec:variance}

Runs vary for two reasons, and we measure each one. The first is the investigation itself. A fresh investigation of the same host can find different behaviours. For that reason, the headline results use $N=10$ fresh investigations per source (Section~\ref{sec:optc}), and the reported ranges reflect this variation. The second is rule generation with the investigation held fixed, that is, whether the Writer and the gate reach the same verdict each time for the same finding. In our data, they do. When generation is repeated five times per finding, each finding passes the gate on either all five repeats or none. The gate-pass rates therefore do not rest on a single run. For practical use, this means that one investigation finds a subset of what a host holds, and the 28 rules of Table~\ref{tab:survival} are the union of many investigations. A team seeking coverage runs several investigations and pools the rules that pass the gate. Rule generation itself need not be repeated.

\subsection{Efficiency}
\label{sec:efficiency}

Trimming the block of query rows inserted into the Analyst's prompt, by dropping columns that are null for a given event, roughly halves the ProvSec token cost and reduces it further on OpTC with no loss of quality. The self-hosted models run on one 24~GB GPU. Generation time depends on output length, so this is a practical way to reduce cost. Capping the open model's output length does not help, because the agents' JSON output reaches two to three thousand tokens, and truncating it loses findings.

\section{Limitations and future work} 
\label{sec:limitations} 
SHARP is an early feasibility study on two datasets. This section lists our identified limitations and, for each point, possible ways to address them. The first limitation is the evaluation size. The headline results rest on ten fresh investigations per source for each of the five models, and the data comprise four attack scenarios for rule generation, three from one Linux dataset and one from a Windows campaign. False positives are measured on held-out hosts for the Windows campaign only. Replication at hundreds of runs per condition is future work. The three ProvSec scenarios and the OpTC host also served as the sources used to develop the pipeline. Held-out benign hosts cover the false-positive side of this concern but not the generation side, which the eight unused ProvSec scenarios would test. The remedy is more data. A third provenance dataset with a documented attack across several hosts, such as CICAPT-IIoT2024, is the next test, and the profile mechanism of Section~\ref{sec:system} makes adding a dataset a one-file change. The second limitation is that the precision result comes from a single organisation. The held-out hosts belong to the same company network as the attacked host, run the same software, and, in 24 cases, supplied the baseline. The software mix of a different organisation may behave differently. The false positives we observed came from three ordinary programs (a disk-cleanup helper, browser automation on a loopback port, and a cloud-storage client), which suggests that a network with more software running from temporary directories would produce more of them. Two measures could help address this limitation: incorporating benign hosts from a second organisation and treating the behaviours identified during investigation as signals evaluated against normal network activity, thereby improving the balance between coverage and false positives observed in the comparison with community rules.

The generated conditions are proposed detections. Each is a single condition over one kind of event, such as a program running from a temporary directory that opens an external connection, and not a sequence of actions in the sense of Indicators of Behaviour. The rules therefore sit at a higher level than exact indicators, but not at the top of the pyramid. Some embed a value specific to the capture, such as an ephemeral port, some would need their AND/OR structure tightened, and most encode the environment's internal IP range to define what counts as external. The mutation test renames four files and changes the external addresses. It does not move the payload out of the temporary directory on which 23 of the 28 rules key, so we do not know whether the rules would survive an attacker who places the payload elsewhere. A mutation that also moves that directory would test this. The coupling to the internal range has two costs. The notion of external must be reset for each deployment, and the shared rule reveals the victim's subnet, so the package leaks environment detail. Replacing these environment-specific values with placeholders that the recipient fills in would address both. The same coupling is what causes an unconfigured community rule to match on benign hosts in Section~\ref{sec:baselines}.

A related gap concerns the four rules that miss the second victim (Section~\ref{sec:optc}). Each is either a correct rule for something the second victim never did or a rule that describes only the first host. They appear to be of the first kind, since the second victim shows no script run from a temporary directory and no remote desktop session, but one further victim cannot settle the question. Separating the two cases would require more victims of the same campaign or a second campaign that repeats the same steps.

On ProvSec, indicator brittleness is only partial, because the dataset lacks genuinely rotating attacker infrastructure, so the strong brittleness result is the OpTC.

The ground truth also limits what recall can mean. For OpTC, it is the red team's log of its own actions, not a label on every event, and Anjum et al.~\cite{anjum2021optc} report that process sources were not always separated correctly. We encountered one such case where a process identifier was shared by the payload and an unrelated updater. The step filters therefore rely on file names and documented artefacts rather than on process identifiers, and the coverage counts should be read as counts over what the log allows us to identify. The missed steps can be addressed by giving the Writer thread fields so it can express the injection, and by a Planner that can request fresh summaries during the investigation instead of working from a fixed orientation, which might reach the shell commands the orientation does not surface.

\section{Conclusion} 
\label{sec:conclusion} 
This paper has introduced SHARP, a system that transforms the findings of an autonomous investigation of a compromised host into shareable behavioural detection rules intended to support threat hunting. The system's capabilities and performance were evaluated through three research questions.

\emph{The first question} asked whether a system of language-model agents, working from a host's raw telemetry with no prior knowledge of the attack, can produce shareable rules that name no specific host, file or address. Within the scope of this evaluation, the results show that it can. SHARP investigates the host, identifies the attacker's behaviours, and writes each as a host-agnostic rule. The gate then runs every rule against telemetry, discards most of the proposals before sharing anything. What remains is a small set of coarse rules that cover the campaign's command channel and the execution of its payload, miss the injection, and remain silent on most, though not all, of the held-out hosts.

\emph{The second question} asked how well those rules withstand the low-cost changes that make shared indicators obsolete and whether they carry over to a second victim of the same campaign, and on the red-team campaign most of them did. A rename cannot break the rules because it doesn't include any of the attacker's names or addresses. Of the 28 rules, 20 continued to operate when the command port changed, and 24 reached a second host struck by the same campaign, whereas the exact indicators from the same investigation largely stopped matching at the first rename. Since the second host sits on the same network, was attacked by the same red team and used the same command channel, this is a weak form of transfer, and transfer to a different campaign remains untested. The rules cover four of the ten documented campaign steps, while the injection, reconnaissance, and the account creation steps appear in the telemetry but are not covered by any rule.

\emph{The third question} asked how much the outcome depends on the choice of model, and in this panel it depended mainly on how many rules a model found. A small cloud model and an open-weight model running on a single consumer GPU reached comparable durability and transfer, so the telemetry can stay on the defender's own machines. 

These answers come with a caveat about how the output should be read, because SHARP produces hunting leads and not alarms for an automated pipeline. A recipient runs a shared rule over its own data, spends some time on the harmless matches, and may detect a campaign that exact indicators would have missed. SHARP automates the step from a raw investigation to a vetted rule.

The results suggest that an attacker's actions can be abstracted automatically into shareable leads, which moves detection content higher up the Pyramid of Pain. The next steps are set out in Section~\ref{sec:limitations}. Beyond them lies cross-host behaviour correlation, so a whole campaign can be shared instead of a single rule, and leads from many defenders can be pooled into one shared resource. \\

\textbf{Availability.} The agent prompts, the generated rules and the per-run results are available at \url{https://github.com/Rub3cula/Papers/tree/main/AIDC2026/SHARP}. The datasets are available from their original publishers.

\textbf{Competing interests.} The authors declare no competing interests
relevant to the content of this paper.

\balance
\bibliographystyle{IEEEtran}
\bibliography{references}
\textbf{LLM Usage Statement.}
LLMs were used for editorial purposes in this manuscript, and all outputs were inspected by the authors to ensure accuracy and originality. Language models are also the object of study: they run the investigation and rule-writing agents of Section~\ref{sec:system}. The authors take full responsibility for the content.

\end{document}